\documentclass[letterpaper,journal]{IEEEtran}
\usepackage[T1]{fontenc}
\usepackage{amsmath,amssymb}
\usepackage{graphicx}
\usepackage{booktabs,array,tabularx}
\usepackage{cite}
\usepackage{etoolbox}
\usepackage[hidelinks]{hyperref}
\patchcmd{\abstract}{---}{:\ }{}{\PackageError{survey}{Abstract separator patch failed}{}}
\patchcmd{\IEEEkeywords}{---}{:\ }{}{\PackageError{survey}{Keyword separator patch failed}{}}
\newcolumntype{L}[1]{>{\raggedright\arraybackslash}p{#1}}
\begin{document}
\bstctlcite{BSTcontrol}
\title{Wireless Communication Researchers in the Era of AI Agents:\\An Analysis of Online Survey Results}
\author{Boyu Ning, Anass Sedrati, and Emil Bj{\"o}rnson%
\thanks{Boyu Ning, Anass Sedrati, and Emil Bj{\"o}rnson are with the Department of Communication Systems, KTH Royal Institute of Technology, 100 44 Stockholm, Sweden (emails: boydning@outlook.com, anass@kth.se, and emilbjo@kth.se).}}
\maketitle

\begin{abstract}
Artificial intelligence (AI) agents increasingly support scientific work, raising questions about the changing role of researchers. We investigate these questions through an anonymous online survey of 310 respondents from a communications-oriented community, most of whom work in wireless and mobile communications. The questionnaire measures the combined use of conversational assistants and agents. The analysis covers all nine items, including reported uses, perceived benefits, concerns, and researcher roles. We use aggregate response counts to establish where frequent use, learning, and concerns necessarily coexist. The findings distinguish widespread use from perceived value and show that routine assistance can coexist with reservations about reliability and independent research skills. Identifying meaningful research directions is the leading perceived researcher role. Building on these observations, we discuss challenges in verification, expertise development, scientific value, and accountability, and propose practices for addressing them. The study offers a descriptive view of a self-selected sample and motivates further evaluation of scientific quality, verification effort, and unaided competence.
\end{abstract}


\section{Introduction}\label{sec:introduction}
\IEEEPARstart{A}{rtificial} intelligence (AI) is changing both scientific discovery and the organization of research~\cite{wang2023science}. Protein structure prediction with AlphaFold demonstrates contributions beyond text generation~\cite{jumper2021alphafold}. Large language models (LLMs) provide a common interface for reading, writing, explanation, and coding, while agents extend that interface by retrieving information, interacting with external systems, and revising actions using feedback~\cite{yao2023react}. Automated research pipelines illustrate how these capabilities could change traditional divisions of research labor~\cite{lu2026scientist}. Recent mathematical results further illustrate this transition. A language-model and Aristotle workflow produced a Lean proof resolving Erd\H{o}s Problem No.~728 after human clarification of the intended statement~\cite{sothanaphan2026erdos}. More recently, a Claude-assisted proof of the Riemann hypothesis was released in Lean and independently machine-checked~\cite{sutherland2026riemann}. These developments highlight both AI's growing contribution to discovery and the continuing importance of human specification, verification, and interpretation. They also raise a practical question in wireless field: how are researchers incorporating AI into everyday scientific work?

\begin{figure*}[!t]
\centering
\includegraphics[width=\textwidth]{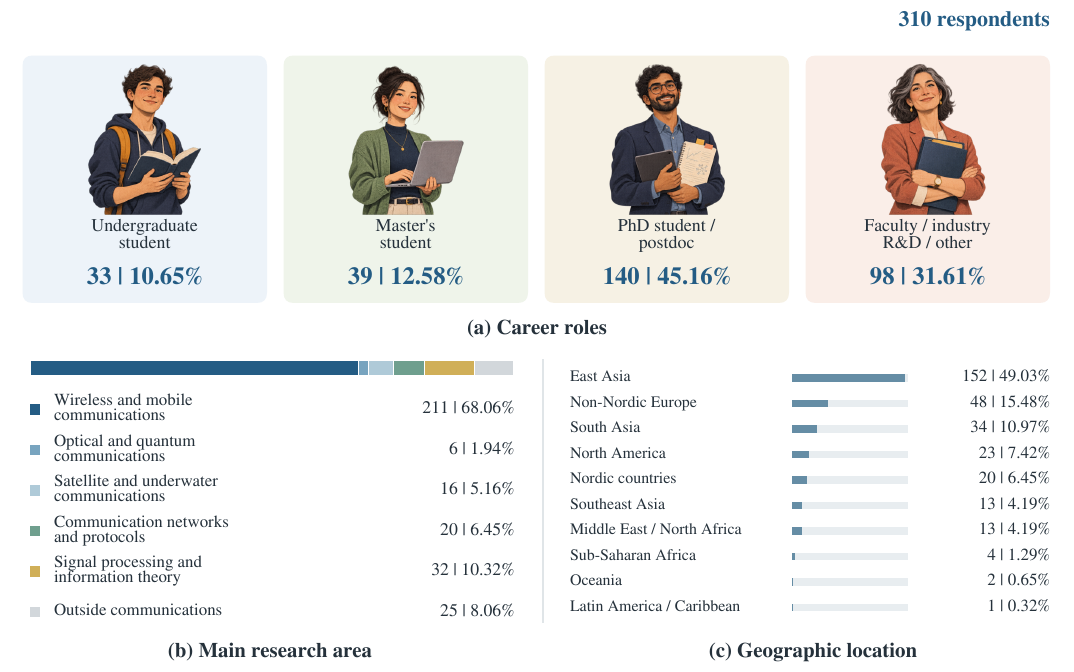}
\caption{Respondent profile ($N=310$ per single-choice item). Numeric pairs give counts and percentages. Role labels use Doctor of Philosophy (PhD) and research and development (R\&D). AI-generated portraits symbolize roles, not individual respondents or measured demographic attributes.}
\label{fig:profile}
\end{figure*}

Classical wireless communications problems range from routing at the network layer and resource scheduling at the link layer to beamforming, modulation and demodulation, and channel coding and decoding at the physical layer~\cite{chiang2007layering}. These problems interact across layers, linking network objectives to transmission constraints. Studies commonly develop system models, formulate optimization problems, and design solution algorithms, as in multiuser beamforming. Complementary analyses characterize outage probabilities for fading links and Cram\'{e}r-Rao bounds on estimation accuracy, as illustrated by wideband localization~\cite{shen2010localization}. Probabilistic modeling may also involve deriving and optimizing an evidence lower bound for variational inference. Across these approaches, substantial effort goes into combining algorithmic techniques, deriving results, implementing simulations, and comparing alternatives under explicit assumptions. Research also advances air-interface technologies through the 3rd Generation Partnership Project (3GPP), requiring researchers to connect theoretical designs to detailed specifications and protocol implementations. Tutorials on New Radio physical channels~\cite{lin2019newradio} and standardized beamforming codebooks~\cite{ning2026codebooks} illustrate how to interpret specifications and translate mathematical models into protocol-compliant designs.

AI agents can assist with these activities, from literature and protocol interpretation to derivation, coding, and writing, and connect them into longer workflows. Faster production, however, leaves open questions about verification, retained expertise, and scientific value. In this article, we examine researchers' practices and perceptions through an anonymous online survey conducted in October 2026 within a communications-oriented community. Fig.~\ref{fig:profile} summarizes the respondent composition. The survey records use frequency, delegated research activities, perceived benefits, concerns, and views of researcher roles. We analyze all nine items and derive overlap bounds from aggregate counts. The findings describe AI adoption and motivate discussion of human research challenges without establishing causal productivity gains.

\section{Background and Related Work}\label{sec:background}
Machine learning learns predictive relationships from data. Deep neural networks learn layered representations, and LLMs use large-scale pretraining to support language interaction, explanation, and code generation~\cite{wang2023science}. An LLM-based agent adds software that maintains task state, selects actions, invokes external programs, and uses observed results to continue toward a goal~\cite{feng2026agentic}. World models address a complementary problem: learning how an environment changes under actions, allowing policies to be developed through simulated interactions~\cite{ha2018worldmodels}. These models predate recent LLM-based agents and can support their planning.

For users, this development expands what can be delegated. A conversational LLM can explain a product or suggest code, while an agent can perform searches or execute a program and revise its steps after receiving feedback. The reasoning and acting (ReAct) framework demonstrates such interaction on information-seeking and simulated shopping tasks~\cite{yao2023react}. A user could specify product requirements and a budget while delegating the searches needed to compare alternatives. Such workflows may reduce repetitive interaction with digital services and shift users' effort toward specifying requirements and reviewing decisions. Benchmark success alone does not establish these benefits in everyday deployment.

The same delegation extends to scientific research. Coscientist combines documentation search, code execution, and laboratory control to plan and perform chemical experiments, including reaction optimization~\cite{boiko2023autonomous}. The AI Scientist connects ideation, implementation, experimentation, analysis, and manuscript writing~\cite{lu2026scientist}. One of its three workshop submissions passed peer review. These examples demonstrate how agents can connect research stages that people previously coordinated manually. Broader claims about research productivity require accounting for unsuccessful attempts, computational resources, and human verification.

Delegating actions also changes the consequences of errors. A misread source or an incorrect assumption may influence the next experiment and propagate into reported conclusions~\cite{feng2026agentic}. Messeri and Crockett warn that greater AI-assisted output can coexist with weaker understanding and narrower scientific inquiry~\cite{messeri2024illusions}. Evaluations should therefore examine the validity and value of completed research, including checking effort, alongside execution speed. Automating wireless research raises questions about how researchers select problems, coordinate research activities, and oversee the resulting work~\cite{bjornson2026human}. Our survey complements this perspective with reported practices, perceived benefits, and concerns.

\section{Online Survey Description}\label{sec:survey}
In October 2026, the questionnaire, \emph{AI in Wireless Communications Research: A Survey}, was disseminated through LinkedIn, chat groups, and email by the research team at the Department of Communication Systems, KTH Royal Institute of Technology. Its invitation described an anonymous three-minute poll for statistical analysis and publication. Participation was voluntary, producing a self-selected sample.

The export contains 310 valid responses for each of nine items: three profile questions, use frequency, research activities, academic communication, concerns, the most-helpful stage, and researcher roles. Five items are single-choice and four permit multiple choices. Frequencies group LLMs and agents together. The highest category, \emph{Heavily dependent (multiple times per day)}, is interpreted as reported frequency, not validated dependence. Activity and concern items capture reported uses and perceptions, not effectiveness or harm.

For each option $j$, we verify the reported percentage as $\widehat{p}_j=100n_j/N$, where $n_j$ is its selection count and $N=310$. All pairs agree after rounding. Single-choice totals equal 310, and multiple-choice percentages use the same denominator. For response groups $A$ and $B$, let $n_A$ and $n_B$ denote their reported counts and $n_{A\cap B}$ the number of respondents belonging to both. Although the full respondent-level answer matrix is unavailable, the overlap satisfies
\begin{equation}
\max(0,n_A+n_B-N)\leq n_{A\cap B}\leq\min(n_A,n_B).
\label{eq:bounds}
\end{equation}
These bounds give the smallest and largest possible overlap consistent with the reported totals. We use them to determine whether some respondents must both use AI frequently and express concerns about it.

\section{Numerical Results and Analysis}\label{sec:results}
Use frequency, selected activities, and the most-helpful stage describe different aspects of adoption. We compare them to identify routine uses, the greatest perceived benefits, and concerns that coexist with frequent use.

\begin{figure}[!t]
\centering
\includegraphics[width=\columnwidth]{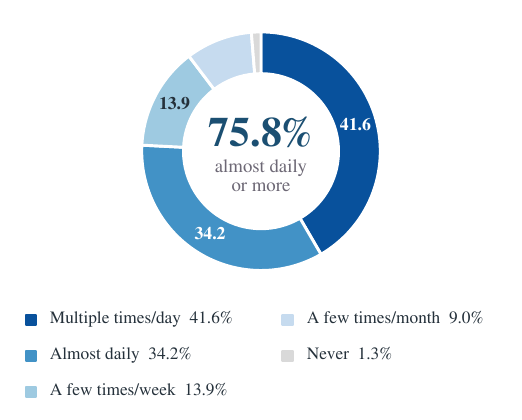}
\caption{Research-use frequency ($N=310$, single choice). The center combines almost-daily and multiple-times-per-day use. The latter was labeled \emph{Heavily dependent} in the questionnaire.}
\label{fig:frequency}
\end{figure}

\begin{figure*}[!t]
\centering
\includegraphics[width=\textwidth]{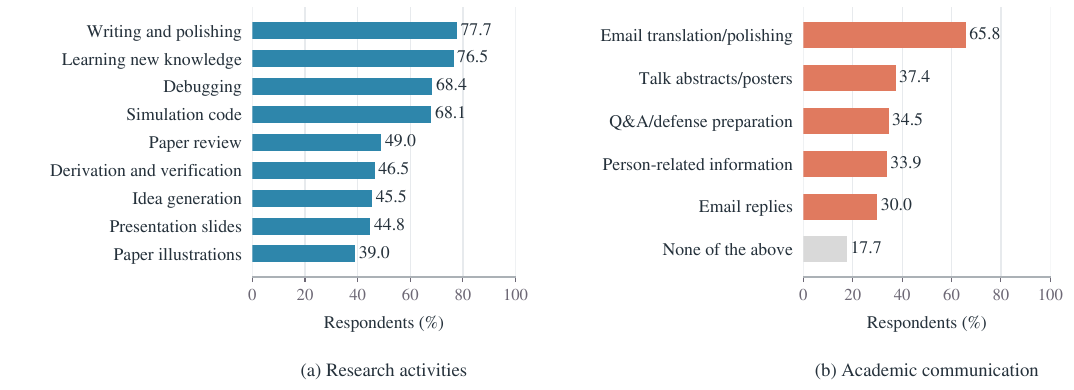}
\caption{Reported research (a) and academic communication (b) uses ($N=310$, multiple choices). Percentages indicate shares of respondents.}
\label{fig:uses}
\end{figure*}

\subsection{Use Patterns and Perceived Benefits}
PhD students and postdocs form the largest role group (45.16\%), followed by faculty, industry R\&D, and other roles combined (31.61\%) in Fig.~\ref{fig:profile}. East Asia contributes 49.03\%. Wireless and mobile communications accounts for 211 respondents (68.06\%), related communications areas for 74 (23.87\%), and respondents outside communications for 25 (8.06\%). The findings therefore describe a communications-oriented sample with a wireless majority, weighted toward research training and East Asia. Individual records are needed to distinguish use patterns by role and region.

Use is frequent (Fig.~\ref{fig:frequency}). Four respondents (1.29\%) report never using AI, 28 (9.03\%) use it a few times per month, 43 (13.87\%) a few times per week, 106 (34.19\%) almost daily, and 129 (41.61\%) multiple times per day. Thus, 235 respondents (75.81\%) use AI almost daily or more frequently. AI is therefore part of routine work for most of this sample, rather than an occasional resource. However, the frequency item combines assistants and agents. Reported frequency does not quantify delegated work or agent autonomy.

Writing and polishing (77.74\%), learning (76.45\%), debugging (68.39\%), and simulation code generation (68.06\%) lead research uses (Fig.~\ref{fig:uses}). Derivation and verification (46.45\%) and idea generation (45.48\%) are less widely selected. This pattern places language assistance and implementation at the center of reported adoption. A plausible explanation is that drafts and runnable code provide relatively immediate feedback, whereas assessing a novel derivation or research direction requires more domain judgment. The survey does not test this explanation. Evaluations should examine both task completion and the quality of scientific decisions.

Code generation and debugging also necessarily overlap. With 211 and 212 selections, respectively, at least 113 respondents select both, following the bound introduced in Section~\ref{sec:survey}. This supports evaluating implementation workflows that include generation, checking, and revision, although it does not show that respondents debug AI-generated code. The nine research options receive 1,598 selections, averaging 5.15 per respondent and indicating use across multiple tasks.

Email translation and polishing receives 204 selections, compared with 93 for handling replies. Simulated question-and-answer (Q\&A) sessions, defense preparation, and person-related information extend assistance beyond manuscript production (Fig.~\ref{fig:uses}). Language support is more widely reported than reply handling, whose wording permits different levels of personal input. Assessments should therefore distinguish improved expression from decisions made on a researcher's behalf. The latter is not measured by this item.

\begin{figure*}[t]
\centering
\includegraphics[width=\textwidth]{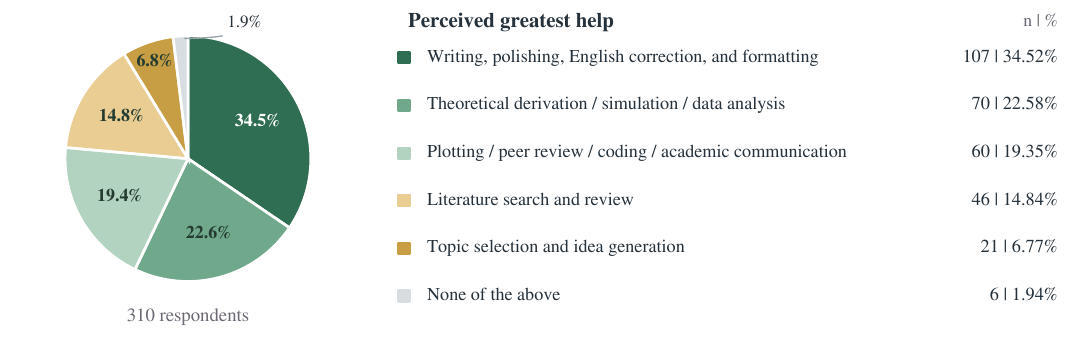}
\caption{Perceived most-helpful stage ($N=310$, single choice). Pie labels use one decimal. The legend gives all activities, counts, and exact percentages.}
\label{fig:benefit}
\end{figure*}

Writing and formatting is the most frequently selected source of greatest help (107, 34.52\%), followed by derivation, simulation, and data analysis (70, 22.58\%). Fig.~\ref{fig:benefit} reports every category. The contrast between use and greatest benefit is especially informative for ideation. Although 141 respondents use AI for ideas, only 21 name topic selection and idea generation as its greatest help. Even if all 21 belong to the former group, at least 120 idea users must select another stage or no stage as most helpful. Thus, experimenting with AI for a task does not imply that the task provides its main perceived value. The forced-choice question measures relative priority, however, so this difference neither establishes dissatisfaction with ideation nor identifies a capability ceiling.

\begin{table*}[t]
\caption{Complete multiple-choice results ($N=310$ per item). Percentages are shares of respondents, not shares of all selections.}
\label{tab:complete}
\centering
\footnotesize
\renewcommand{\arraystretch}{1.12}
\begin{minipage}[t]{0.49\textwidth}\vspace{0pt}
\begin{tabularx}{\linewidth}{@{}Xrr@{}}
\toprule
\textbf{Response option} & \textbf{$n$} & \textbf{\%}\\
\midrule
\multicolumn{3}{@{}l}{\emph{Roles AI has played in research}}\\
Learning new knowledge & 237 & 76.45\\
Assisting with writing and polishing & 241 & 77.74\\
Generating illustration figures for papers & 121 & 39.03\\
Assisting with paper review & 152 & 49.03\\
Theoretical derivation and verification & 144 & 46.45\\
Creating presentation slides & 139 & 44.84\\
Helping generate new ideas & 141 & 45.48\\
Generating simulation code & 211 & 68.06\\
Fixing bugs and debugging & 212 & 68.39\\
\addlinespace
\multicolumn{3}{@{}l}{\emph{Academic communication and collaboration}}\\
Translate and polish emails & 204 & 65.81\\
Handle email replies (sometimes with no personal input) & 93 & 30.00\\
Write talk abstracts or poster text & 116 & 37.42\\
Simulate Q\&A and prepare for defense & 107 & 34.52\\
Search for person-related information & 105 & 33.87\\
None of the above & 55 & 17.74\\
\bottomrule
\end{tabularx}
\end{minipage}\hfill
\begin{minipage}[t]{0.48\textwidth}\vspace{0pt}
\begin{tabularx}{\linewidth}{@{}Xrr@{}}
\toprule
\textbf{Response option} & \textbf{$n$} & \textbf{\%}\\
\midrule
\multicolumn{3}{@{}l}{\emph{Main concerns about AI in research}}\\
Inaccurate AI-generated content or hallucinations & 218 & 70.32\\
Lowering the barrier to entering academia & 76 & 24.52\\
Overpublishing has devalued academic papers & 144 & 46.45\\
Academic misconduct or plagiarism risks & 132 & 42.58\\
Data privacy and confidentiality issues & 148 & 47.74\\
Overreliance on AI weakening own skills & 192 & 61.94\\
Others & 3 & 0.97\\
\addlinespace
\multicolumn{3}{@{}l}{\emph{Roles of researchers in the AI era}}\\
Show research taste and style & 130 & 41.94\\
Discover meaningful research direction & 215 & 69.35\\
Define the evaluation metric and constraints & 132 & 42.58\\
Carry out experiments & 100 & 32.26\\
Promote research outputs & 80 & 25.81\\
Manage research teams in the real world & 120 & 38.71\\
Bear legal responsibility & 82 & 26.45\\
Teaching and research training & 129 & 41.61\\
Anything else to emphasize & 11 & 3.55\\
\bottomrule
\end{tabularx}
\end{minipage}
\end{table*}

\subsection{Concerns and Researcher Roles}
Hallucinations (218, 70.32\%) and possible skill erosion through overreliance (192, 61.94\%) are the leading concerns. They point to different research challenges. The first concerns whether an output is valid, while the second concerns whether a researcher retains the ability to judge it. Improving factual reliability would therefore address only part of the concern profile. Privacy, publication devaluation, misconduct, and lower entry barriers also receive substantial attention. These selections indicate anticipated concerns, not verified incidents or their severity. The entry-barrier item does not separate attitudes to academic standards and access.

The three supplementary responses read ``\emph{AI referring to crap papers and knowledge}'', ``\emph{A big question mark on the value proposition of rigorous research, especially incremental research}'', and ``\emph{AI suggestions not the best options}''. Together they extend the discussion beyond fabricated facts to weak source selection, research value, and suboptimal advice. A response can be factually plausible yet direct attention toward an uninformative reference or an unimportant question. Consequently, checking correctness alone may miss failures in scientific relevance. These comments do not establish prevalence.

\begin{figure*}[!t]
\centering
\includegraphics[width=\textwidth]{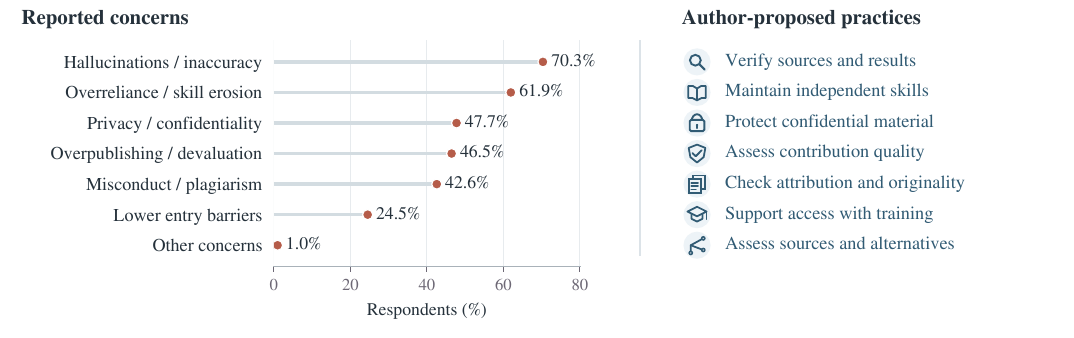}
\caption{Reported concerns ($N=310$, multiple choices) and author-proposed practices. Dots show selection percentages on a common scale. Row alignment and icons illustrate our recommendations, not measured associations or effectiveness. Exact counts appear in Table~\ref{tab:complete}.}
\label{fig:concerns}
\end{figure*}

Discovering meaningful research directions is the leading researcher role (215, 69.35\%). Together with the low priority of ideation as AI's greatest benefit, this suggests a distinction between generating candidate ideas and choosing consequential questions. Evaluation metrics, research taste, and teaching each receive more than two fifths of responses, emphasizing judgment and training. Table~\ref{tab:complete} reports all offered roles, including 11 open-ended selections.

The 11 written responses broaden this picture. They emphasize creating a vision, asking the right questions, connecting related disciplines, and contributing new ideas, technical depth, and information beyond large datasets. One respondent stresses physical intuition and interpretation even if AI performs theoretical derivations, and considers AI weak at these activities. Another writes ``\emph{Manage agentic research teams}''. Other comments describe AI-assisted figure production as becoming routine, grammar correction and paraphrasing, and baseline generation and comparative analysis to improve research value. The answers mix AI use with human roles.

One respondent writes ``\emph{In the near future, I am afraid that there will be nothing that human can do better than AI}''. Another advocates learning from AI but uses the ambiguous phrase ``\emph{do things right instead of do right things}''. We retain this wording without inferring the intended distinction. The comments express confidence in human judgment alongside uncertainty about future roles. They establish neither AI superiority nor the prevalence of these views.

\subsection{Coexistence of Use and Concern}
Let $D$ denote frequent users (235), $H$ those selecting hallucinations (218), and $S$ those selecting skill erosion (192). Equation~\eqref{eq:bounds} gives $143\leq n_{D\cap H}\leq218$ and $117\leq n_{D\cap S}\leq192$.
At least 60.85\% of frequent users therefore express concern about hallucinations, and at least 49.79\% express concern about skill erosion. These concerns cannot be attributed solely to respondents who rarely use AI. Frequent use is thus compatible with reservations about reliability and competence, rather than evidence of unconditional trust. The survey does not reveal whether respondents manage these reservations through independent checks, tolerate them for particular tasks, or change their research practices after failures.

Of 237 respondents using AI to learn and 192 concerned about skill erosion, at least $237+192-310=119$ belong to both groups. This is at least 50.21\% of those reporting learning use. Assistance with understanding and concern about dependence therefore coexist within a substantial part of the learning group. This supports evaluating immediate comprehension and later unaided competence separately. It does not establish that learning with AI causes research skill erosion.

For the 211 respondents in wireless and mobile communications, denoted by $W$, the same argument gives $136\leq n_{W\cap D}\leq211$. Thus, at least 64.45\% of this subgroup use AI frequently. High overall use cannot be explained solely by respondents outside the primary wireless category. This lower bound applies to the sampled wireless respondents. It does not estimate population adoption. The bounds also leave the exact intersections and associations between responses unknown.

\section{Challenges for Human Researchers}\label{sec:challenges}
The concerns motivate practices for checking results, preserving research skills, and assigning responsibility for published claims. Fig.~\ref{fig:concerns} summarizes our proposals, whose effectiveness was not measured by the survey.

\subsection{Verification Capacity as a Research Constraint}
Frequent coding use alongside hallucination concerns suggests that faster production may increase verification demands. A simulator can execute correctly while implementing the wrong channel model or comparing unequal resource budgets. The scarce resource may therefore become the ability to identify which plausible outputs deserve confidence.

Validation should use evidence independent of generation, including tractable limiting cases, separately implemented baselines, and reserved channel realizations. An agent checking its own work may repeat its assumptions. Formalization can strengthen confidence in a stated theorem~\cite{sothanaphan2026erdos}, while leaving its relevance and physical assumptions open to human judgment. Speed gains should account for checking time.

Predefined criteria, falsification tests, and failed runs should be recorded to measure independently checked findings per hour, including specification and review time.

\subsection{Developing Expertise While Delegating Work}
The overlap between learning use and skill concerns identifies a training challenge. Assistance can remove obstacles while reducing opportunities to confront errors and learn why a method fails. Researchers need the expertise to detect answers that address a different question from the one posed. The comment on physical intuition highlights the need to relate equations to the behavior of the modeled system.

Training can combine assisted work with independent derivation and debugging. For a wireless simulation, researchers could predict limiting behavior before inspecting generated code and explain deviations. A beamforming exercise could ask which interference terms remain as transmit power increases, requiring the researcher to connect algebra with the assumed propagation model and receiver processing.

Exercises can include confidently wrong suggestions that researchers must identify and correct. Students could justify their decisions before seeing a reference answer, then complete delayed unaided tasks under a different channel model.

\subsection{Scientific Value, Access, and Accountability}
Lower production costs could reward minor variations of existing designs under publication-based incentives. Evaluation should examine whether a result changes understanding under credible assumptions. For example, a small rate gain should be assessed under channel uncertainty, hardware limits, and comparable computational budgets. Similar assistants may also narrow the range of research questions~\cite{messeri2024illusions}.

The response about managing agentic research teams also highlights responsibility for agent decisions. Researchers should assign checks and approval of claims, especially when agents share models or sources and may repeat errors. Recording model versions, sources, code changes, and independent checks would support accountability. Agent access to unpublished data should be limited to what each task requires. Shared validation resources and training could support wider participation. Comparisons should measure time to valid results, checking effort, and later unaided competence.

\section{Conclusion}\label{sec:conclusion}
This paper examined all nine items of an anonymous survey of 310 respondents from a communications-oriented community. AI use is frequent in the sample, with 75.81\% reporting use almost daily or multiple times per day. The leading applications are writing and polishing, learning, debugging, and simulation code generation, selected by 77.74\%, 76.45\%, 68.39\%, and 68.06\% of respondents, respectively. Hallucinations and possible skill erosion through overreliance are the leading concerns, reported by 70.32\% and 61.94\% of respondents, respectively. Aggregate overlap bounds establish that at least 143 respondents both use AI almost daily or more frequently and express concern about hallucinations. Frequent use and concern thus coexist in the sample. Identifying meaningful research directions is the most frequently selected researcher role, reported by 69.35\% of respondents.

Use frequency and perceived benefit capture different aspects of adoption. Future evaluations should measure verification effort, retained expertise, and scientific value. These self-selected, aggregate responses establish neither population prevalence nor causal effects, and do not distinguish conversational assistance from agent delegation.

\bibliographystyle{IEEEtran}
\bibliography{references}
\end{document}